# Mechanical Route to the Line Tension of a Liquid Lens

José M. Carlos-Pérez,[1] Martha A. Lemus-Solorio,[2] Alfonso Lemus-Solorio,[1] Mariana Ramos-Estrada,[1] and José L. Rivera[2,*]

*[1]Department of Chemical Engineering, Universidad Michoacana de San Nicolás de Hidalgo, Morelia 58000, Michoacán, Mexico*

*[2]Department of Physico-Mathematical Sciences, Universidad Michoacana de San Nicolás de Hidalgo, Morelia 58000, Michoacán, Mexico*

The line tension of a droplet resting on another liquid controls the stability of nanoscale lenses, yet reported values disagree in sign and magnitude and contact-angle routes are unreliable. By molecular dynamics, we obtain it mechanically from the stress along and across a band with straight contact lines, with independently measured planar tensions and no contact angle. The estimator is independent of the dividing surfaces, whereas angle-based tensions change it by its magnitude. For three Lennard-Jones pairs with contact angles from 40° to 93° it is negative, about −2 pN in argon units.

[*]Contact author: jlrivera@umich.mx

A droplet that rests on the surface of another, immiscible liquid forms a lens bounded by a three-phase contact line. The excess free energy per unit length of that line, the line tension $\tau$, is negligible for millimetric lenses but competes with the interfacial tensions when the lens is a few nanometres across, where it shifts the contact angles and can decide whether a small lens survives or spreads [1–3]. Despite decades of work, experimental values for liquid lenses span several orders of magnitude and both signs [4–6], largely because $\tau$ is extracted from contact angles, most often from their dependence on lens size, a route in which adsorbed films, curvature corrections and the location of the interfaces all contribute at the same order [4,7]. Simulations of droplets on solids [8,9] and the kinetics of drying of water in hydrophobic nanopores [10] place it in the piconewton range, of the order of a surface tension times a molecular diameter; simulations also show that molecules adsorbed at the contact line can change it by an amount comparable to its magnitude [8].

Molecular simulation should be able to settle the magnitude and sign for a well-defined model, but here too the angle route has proved unreliable. For droplets on solids, the apparent line tension obtained from contact angles depends on the definition of the interface and mixes the line tension with stiffness and Tolman-type terms [7,11–13], and measurements of it on sessile droplets have recently been reported to be spurious at all length scales, driven by body forces and by scatter in the angles [14]. For cylindrical sessile droplets the line tension does not even enter the generalized

Young equation at first order, and the size dependence of the contact angle comes from adsorption at the interfaces [15]. A mechanical route, based on the stress anisotropy of a system with straight contact lines, needs no angle measured on the shape of the interface and has been applied to solid–liquid–vapor lines [16,17]. For three fluid phases, the local stress anisotropy around straight contact lines has been mapped in a Lennard-Jones gas–liquid–liquid system, without a value of the line tension [18]. To our knowledge no line tension has been obtained by this route for a liquid lens on a liquid, where all three interfaces are fluid, the Neumann triangle replaces Young’s equation, and line tensions have so far been inferred from contact angles [19,20]. Simulations of nanometric lenses with straight contact lines at a liquid–liquid interface verified the Neumann triangle and the Laplace equation with tensions from the mechanical route, but did not address the line tension [21].

Here we measure $\tau$ for a lens of a liquid B on a free-standing film of a liquid A, both Lennard-Jones fluids, in equilibrium with their vapor. We use bands of B that cross the periodic box [21], so that the two contact lines are straight and $\tau$ contributes to the stress along the band but not across it. The interfacial tensions of the lens are measured separately in planar geometry, so nothing is taken from the shape of the lens except lengths.

The substrate is a free-standing Lennard-Jones film of the kind whose stability and surface tension we have characterized as functions of thickness and lateral size [22,23]. It contains 34 713 atoms of A (thickness $17\sigma$) at $T^* = 0.72$, with all interactions truncated at $7.5\sigma$ and no long-range correction; $\sigma$ and $\varepsilon$ are the parameters of A and all quantities are in these units. B has $\sigma_{BB} = 1.5$ and $\varepsilon_{BB} = 1.0$, with $\sigma_{AB} = 1.25$; the cross attraction $\varepsilon_{AB} = 0.4$, 0.5 and 0.6 sets the contact angles. Bands of 2000 to 8000 atoms of B were simulated in boxes of $49.6 \times 49.6 \times 60$ and $49.6 \times 74.4 \times 72\ \sigma^3$ (the second with 52 070 atoms of A); one band was also run in boxes of $49.6 \times 49.6 \times 72$ and $49.6 \times 99.2 \times 72\ \sigma^3$ to test for finite-size effects. All runs were at constant volume with a Nosé–Hoover thermostat and a time step of 0.005, for $10^7$ steps after $4 \times 10^6$ of equilibration, and analyzed in 200 blocks, with LAMMPS and its GPU package [24,25]. Figure 1 shows the density map of one band: the upper surface of B and the A–B interface are circular arcs that meet the flat film at the contact line. Details of all systems and analyses are given in the Supplemental Material [26].

The planar tensions come from a thick layer of B on the film [Fig. 2(a)]. The profile of $P_N - P_T$, the difference between the components of the pressure tensor normal and tangential to the film, $P_N = P_{zz}$ and $P_T = (P_{xx} + P_{yy})/2$, has three separate peaks, one per interface, and returns to zero between them when the layer of B is thicker than twice the cutoff, so that the integral over each peak is a tension. The profile is computed from the per-atom virial, whose integral over an interface equals that of the Irving–Kirkwood profile [27]. We find $\gamma_{AB} = 0.9591 \pm 0.0013$ and $\gamma_B = 0.4259 \pm 0.0005$ for $\varepsilon_{AB} = 0.5$ (five replicas), against $\gamma_A = 1.0508 \pm 0.0005$ for the clean film. $\gamma_B$ is 1.7% below the value for pure B ($0.4334 \pm 0.0005$) because A dissolves in B and adsorbs at its surface. The film next to a band is not clean either: it carries an adsorbed layer of B in equilibrium with the lens, which lowers its tension to $\gamma_A^{eff} = \gamma_A - \Pi$, with a surface pressure $\Pi \approx 0.018$.

For a band along x in a box of length $L_x$ along the band and width $L_y$ across it, we integrate the stress anisotropy over the upper half of the system, from the mid-plane of the film to the top of the box, along and across the band: $S_\parallel = \int (P_{zz} - P_{xx})\, dz$ and $S_\perp = \int (P_{zz} - P_{yy})\, dz$, both averaged over the area of the box, $L_x L_y$. $L_y S_\parallel$ is the force that the upper half exerts along the band across a plane perpendicular to it; it contains each interface weighted by its width, the two contact lines, and the excess pressure inside the lens. Across the band the contact lines do not contribute and the force is the same on every plane parallel to the band, so $S_\perp$ is the tension of the bare film next to it, $\gamma_A^{eff}$. The lower half of the system holds only the clean lower face of the film, which contributes equally along and across and is left out. With the geometry of Fig. 1(a),

$$2\tau = L_y S_\parallel - (L_y - 2w) S_\perp - \gamma_B s_B - \gamma_{AB} s_{AB} + \Delta p A \qquad (1)$$

Here $w$ is the half-width of the band, $s_B$ and $s_{AB}$ the arc lengths of the upper and lower interfaces of the lens, $A$ the area of its cross-section, and $\Delta p$ the Laplace pressure. The geometric quantities require dividing surfaces, which we take as contours of the density of B at a fraction $f$ of its liquid value. Equation (1) is the stress-anisotropy relation of Shao et al. [18], extended with the Laplace term for curved interfaces and with the planar tensions held fixed. Neither a contact angle nor the tension of a reference film enters it. The essential point is that $\gamma_B$, $\gamma_{AB}$ and $\Delta p$ in Eq. (1) are fixed numbers, the planar tensions and one pressure jump, and are not re-derived from the angles of each contour. Then a displacement of the dividing surfaces changes the terms of Eq. (1) by amounts that cancel to first order when the Neumann triangle and the Laplace equation hold [28]. For a lens this independence has been shown to survive the curvature of the interfaces, provided the Laplace pressure enters the decomposition of the free energy [7], as it does in Eq. (1) through the term $\Delta p \cdot A$; for a liquid on a solid it depends on how the solid–fluid tensions are defined [7,16]. Since Eq. (1) uses the planar tensions, without curvature corrections, the independence of $\tau$ from $f$ still has to be tested.

Figure 3(a) shows that it holds. Between $f = 0.2$ and $0.6$, $\tau$ from Eq. (1) changes by at most 0.035, while the common alternative, in which the tensions are obtained from the angles of each contour, changes by 1.0 over the same range and even changes sign relative to its value at $f = 0.5$. The cancellation rests on the force balance at the contact line, which we can test with no adjustable quantity [Fig. 2(b)]: with the planar tensions and the fitted angles, the horizontal and vertical components of the Neumann triangle close to $+0.002 \pm 0.001$ and $-0.002 \pm 0.002$ for $\varepsilon_{AB} = 0.5$. For $\varepsilon_{AB} = 0.4$ and 0.6 the horizontal component closes, but the vertical one leaves $-0.009 \pm 0.003$ and $-0.016 \pm 0.003$, equivalent to about 1° in the lower angle; we have not identified its origin.

Nine bands with $\varepsilon_{AB} = 0.5$, with half-widths from 11 to $23\sigma$, give $\tau = -0.40 \pm 0.02$ (statistical) $\pm\ 0.02$ (planar tensions) [Fig. 3(b)]; the second uncertainty grows with the arc lengths, from 0.02 for the narrowest band to 0.03 for the widest. In argon units ($\sigma = 3.405$ Å and $\varepsilon/k_B = 119.8$ K for A) this is $-2.0$ pN; the conversion only sets a scale, since B and the cross interaction do not represent a specific substance. The line tension is also negative for the other two pairs, $-0.35 \pm 0.02 \pm 0.02$ for $\varepsilon_{AB} = 0.4$ (ten bands) and $-0.49 \pm 0.02 \pm 0.03$ for $\varepsilon_{AB} = 0.6$ (three bands), while the upper contact angle goes from 93° to 40° [Fig. 3(c)]: it becomes more negative as the cross attraction increases, by $0.14 \pm 0.02$ over this range. These values are means weighted by the block error of each band. For $\varepsilon_{AB} = 0.5$ the bands scatter somewhat more than their errors predict ($\chi^2 = 16.6$ for 8 degrees of freedom), and the error of the mean has been enlarged by $(\chi^2/\nu)^{1/2} = 1.4$.

Simulations of the same band in four boxes of different width and height give values consistent with a single one, and reducing the cutoff to $5\sigma$ changes $\tau$ in the same proportion as the tensions (Appendix A).

Circular lenses provide a consistency check rather than an independent measurement, because there $\tau$ enters only through the force balance $\tau/r_c = \gamma_A^{eff} - \gamma_B \cos \theta_B - \gamma_{AB} \cos \theta_{AB}$, which requires the angles. Using the film tension of each lens, seven lenses with $\varepsilon_{AB} = 0.5$ and contact radii from 12 to $17\sigma$ give $-0.34 \pm 0.02$ with both angles fitted and $-0.45 \pm 0.02$ with the lower angle taken from the vertical balance [Fig. 3(d)]. The two estimates bracket the value from the bands, and their difference measures the uncertainty of the angle route even in this favorable case.

The lens and the film around it are in mutual equilibrium: the density of B in the vapor follows the Kelvin relation with no fitted parameter, and the surface pressure of the film next to the bands agrees with the isotherm of planar adsorbed layers. The contact line also carries an excess of B, $\Lambda = 0.5 \pm 0.1\ \sigma^{-1}$ (Appendix B).

What do these numbers imply? The length $|\tau|/\gamma_B$ is $0.9\sigma$, about 0.3 nm in argon units, which is the scale $\tau \sim \gamma\sigma$ found for droplets on solids [8] and, with negative sign, for water in hydrophobic nanopores [10]. A negative value of similar size, $-0.52\ k_BT/\sigma$, was obtained from a free-energy route with straight contact lines for the interface of a symmetric Lennard-Jones mixture that meets a wall at 90° [29], and the mechanical route gives a minimum of order $-\gamma\sigma$ near 90° for a Lennard-Jones liquid between solid walls [16]. There $\tau$ rises toward positive values close to the wetting transition, where the contact angle vanishes; over the range studied here, with the upper angle between 93° and 40°, we find no such rise, and $\tau$ becomes more negative. For water nanodroplets on a solid, simulations likewise give a negative $\tau$ throughout partial wetting, down to contact angles of about 50°, and a positive value only in the completely wet state [30]. The comparison is only qualitative: their substrate is rigid and ours deforms, their angle is that of Young’s equation and ours is one angle of a Neumann triangle, and our three points lie far from wetting, so the regime in which $\tau$ changes direction may not have been reached. The line-tension correction to the cosine of the contact angle of a lens of contact radius $r$, of order $\tau/(\gamma_B r)$, is then 3% at $r = 10$ nm and 30% at 1 nm: for simple fluids the contact line matters only below some ten nanometres and, being negative, it favors a slightly more extended lens. Reported values for liquid lenses, from experiment and from simulations based on contact angles, are compared in Appendix C.

In summary, the mechanical route with independently measured planar tensions gives a line tension for a liquid lens on a liquid that requires no contact angle and no reference film, and does not depend on where the interfaces are drawn: only lengths and an area are taken from the shape of the lens. For three Lennard-Jones pairs it is negative, $-0.3$ to $-0.5$ $\varepsilon/\sigma$, about $-2$ pN in argon units.

*Acknowledgments*—This study received financial support from an internal grant (18379) provided by the Universidad Michoacana de San Nicolás de Hidalgo. J. M. C.-P., M. A. L.-S. and A. L.-S. thank SECIHTI (Mexico) for graduate scholarships. An AI tool (Claude, Anthropic) was used to assist in writing the analysis scripts and to draft and edit the text. The authors reviewed and verified all the content and take full responsibility for it.

*Data availability*—The data that support the findings of this Letter are not publicly available; they are available from the contact author upon reasonable request.

# End Matter

## *Appendix A: Finite-size and cutoff tests*

To test for finite-size effects, the same band ($\varepsilon_{AB} = 0.4$, 3000 atoms of B, half-width $11\sigma$) was simulated in four boxes of $49.6 \times 49.6 \times 60$, $49.6 \times 49.6 \times 72$, $49.6 \times 74.4 \times 72$ and $49.6 \times 99.2 \times 72$ $\sigma^3$, with two runs in each. They give $-0.42 \pm 0.04$, $-0.36 \pm 0.03$, $-0.33 \pm 0.03$ and $-0.39 \pm 0.06$: there is no trend with the width or the height of the box, and the eight runs are consistent with a single value, $-0.36 \pm 0.02$ ($\chi^2 = 5.4$ for 7 degrees of freedom). Two larger bands of the same pair, with half-width $16\sigma$, give $-0.28 \pm 0.04$, which differs from that value by 1.9 standard errors. Within these errors $\tau$ depends neither on the box nor on the width of the band. Wider boxes are not advantageous for Eq. (1): the error of $\tau$ grows with the width of the bare film, because the noise of $S_\perp$ is multiplied by $L_y - 2w$. Finite-size corrections to interfacial tensions are of order $\ln L/L^2$ in units of $k_BT$ [31]; at our lateral size this is about $10^{-3}$, comparable to the statistical error of the planar tensions, so that their effect on $\tau$ would be at most of the order of the second uncertainty quoted above.

The values refer to the fluid truncated at $7.5\sigma$. Reducing the cutoff to $5\sigma$ lowers $\gamma_A$, $\gamma_{AB}$ and $\gamma_B$ by 7, 8 and 19%, and the line tension to $-0.36 \pm 0.02$ (six bands in two boxes, mutually consistent, $\chi^2 = 3.4$ for 5 degrees of freedom), a ratio of 0.89 to the value at $7.5\sigma$: a change of the same relative size as that of the tensions and within 1.5 standard errors; the estimator remains independent of the contour.

## *Appendix B: Equilibrium between lens and film, and line excess*

Two further checks show that the lens and the film around it are in mutual equilibrium. The density of B in the vapor increases with the curvature of the surface of B, $1/R$ for bands and $2/R$ for lenses, where $R$ is the radius of curvature of that surface, and follows the Kelvin relation with no fitted parameter once the non-ideality of the vapor is included through its second virial coefficient [Fig. 4(a)]; the agreement, about 2%, is limited by the saturation density over the planar surface. And the surface pressure of the film next to the bands, $0.018 \pm 0.001$, agrees with the isotherm of planar adsorbed layers at the same vapor density, $0.017 \pm 0.001$ [Fig. 4(b)]: the film beside a lens is the planar adsorbed layer at the chemical potential fixed by the curved liquid. This matters for any force balance: by the Kelvin relation the film next to a lens is at a higher chemical potential than next to a band of the same radius, and by the Gibbs adsorption equation its tension is correspondingly lower (Secs. 2.3 and 2.4 of Ref. [1]).

The liquid of the lens also accumulates at the contact line itself. A Gibbs decomposition of the number of B atoms into the lens, the vapor, the three interfaces and the line, with the dividing surfaces at $f = 0.5$, leaves a line excess $\Lambda = 0.5 \pm 0.1\ \sigma^{-1}$ in the three systems, independent of the size of the band. Unlike $\tau$, $\Lambda$ depends on the choice of dividing surfaces [1]. An excess of this size indicates how sensitive $\tau$ may be to the chemical potential of B: the adsorption equation of the line in its classical form, $d\tau = -\Lambda \cdot d\mu$ [1,32], gives $|d\tau/d\mu_B|$ of the order of $\Lambda$. For a solid–liquid–gas line, the line excesses obtained with zero-adsorption dividing surfaces do account for the change of $\tau$ with the pressure of an adsorbing gas [32]. Here this is only an order-of-magnitude argument. The equation holds for macroscopic three-phase equilibrium, in which a two-component system at fixed temperature has no chemical potential left to vary [7]; the adsorption that enters it is a relative one, not the $\Lambda$ of a particular set of dividing surfaces; and for three fluid phases the complete equation carries a further term in the variations of the contact angles, which vanishes only when the angles do not change or on approach to wetting [32–34]. In our bands $\mu_B$ varies because the surface of the lens is curved, through the Kelvin relation, which lies outside that limit. With these reservations, the estimate is as follows. The smallest band has the most curved surface and therefore the highest $\mu_B$; with $\Lambda \approx 0.5$, the difference of $\mu_B$ between our smallest and largest bands would make $\tau$ about 0.03 more negative in the smallest one. A shift of this size is below the statistical error of a single band (0.04 to 0.07) and comparable to that of the mean (0.02), so our data could not resolve it, and indeed the line tensions of the bands show no trend with their size [Fig. 3(b)].

## *Appendix C: Comparison with reported values*

In absolute terms $\tau$ is of order $10^{-12}$ N, the value on which simulations that do not rely on contact angles agree for droplets on solids [14]. This is also the magnitude calculated for a straight contact line from the disjoining-pressure isotherm of the wedge of a dodecane lens on water, where the sign depends on the thickness of the film next to the lens [4], and both the magnitude and the sign that an interface-potential theory gives for n-alkanes on water away from a wetting transition [35]. That theory treats the water as a rigid substrate, so that the vertical force at the contact line is not balanced and the line tension depends on the dividing surface, which is fixed there by the wetting film [35]. In our case both liquids deform, the vertical balance is measured [Fig. 2(b)], and $\tau$ is independent of the dividing surfaces. Measured values for oil lenses on water are larger and of both signs: from $10^{-12}$ to $10^{-10}$ N when taken from the dependence of the lens angle on its radius [4,5], and $-10^{-6}$ N from the quadrilateral relation applied to millimetric lenses [6]. A thin film in equilibrium with the lens gives a size dependence of the contact angle that appears as a line tension of the order of a surface tension times a molecular diameter [36], and may contribute to these apparent values, which have also been attributed to body forces and to scatter in the measured angles [14]. The interferometric value for dodecane on water is positive, $+1.6 \times 10^{-11}$ N [4], whereas ours is negative. The two are not in conflict: stability does not restrict the sign of $\tau$ [1], the systems differ, and the measured value is itself ten times the one calculated for the same lens [4]. Our simulations display that contribution directly: the tension of the film next to a lens depends on the size of the lens through the Kelvin relation. The comparison is one of orders of magnitude between different systems.

A reference value free of contact angles is also needed in simulation. Line tensions of liquid–liquid–vapor contact lines have been inferred from contact angles, through a modified Young equation, in molecular models of phase-separated aerosol nanodroplets. For nonane on water the value that reproduces the simulated angles is $-21$ pN, although its effect on the angle is within the uncertainty of the surface tensions, and the force balance with the fitted tangents gave scattered values of both signs [19]. For dodecane on water the same route gives from $-46$ to $+14$ pN depending on the force field and the salt content, and down to $-1.7$ nN with suberic acid added as a surfactant [20]. The line tension also enters the Gibbs energy of such particles when they are partially engulfed, a term that is usually neglected [37], and the barrier for the nucleation of a droplet on the surface of another liquid, for which $-5.7$ nN has been inferred for water on dodecane from nucleation rates [38,39]. Equation (1) applies directly to these cases provided a band with straight contact lines can be prepared.

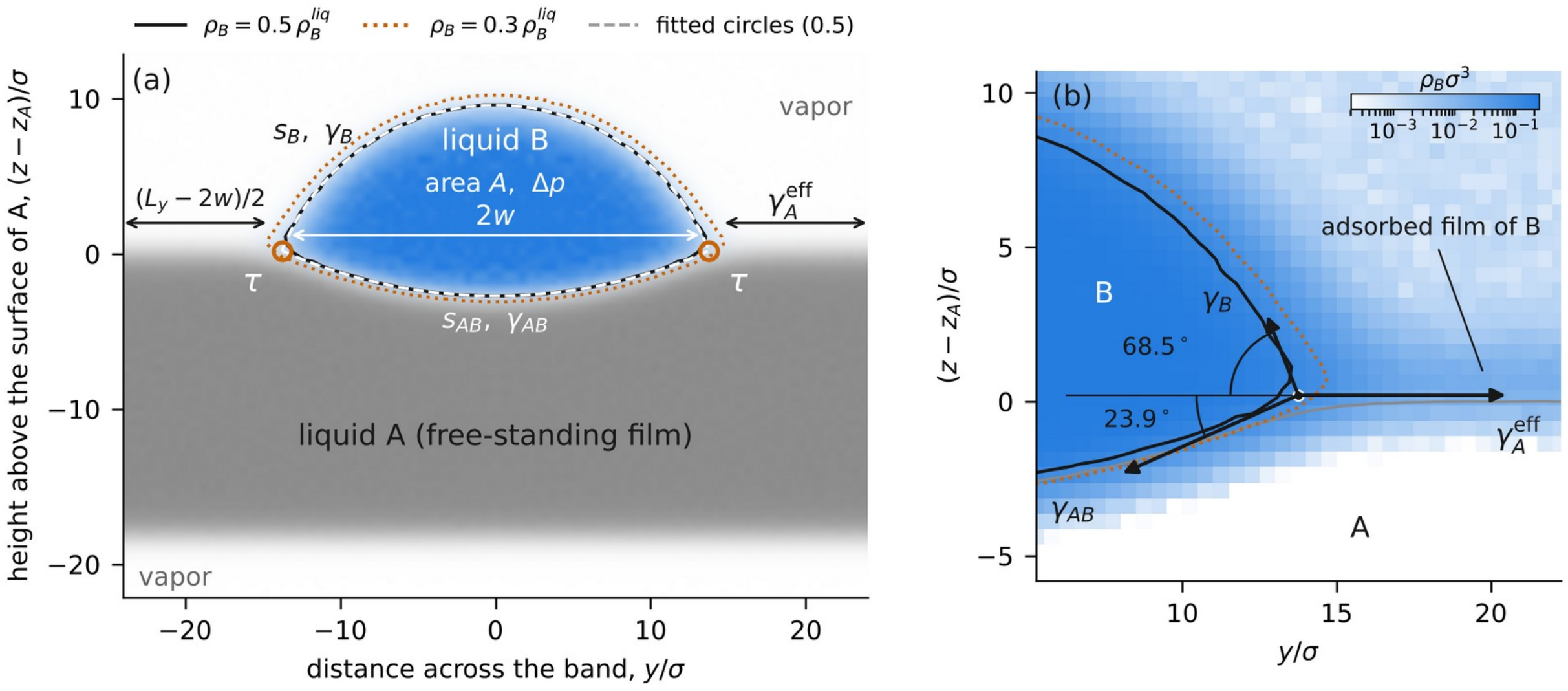

FIG. 1. (a) Density map of a band of B (blue) on the film of A (gray) for $\varepsilon_{AB} = 0.5$, averaged along the band; contours at 0.5 (solid) and 0.3 (dotted) of the liquid density of B and fitted circles. The band runs along x, perpendicular to the page. The labels mark the terms of Eq. (1): the bare film on both sides of the band ($\gamma_A^{\mathrm{eff}} = S_\perp$, $L_y - 2w$), the two arcs of the lens ($s_B$, $s_{AB}$), its cross-section ($A$, $\Delta p$) and the two contact lines ($\tau$). (b) Contact line region with the three tensions and the contact angles.

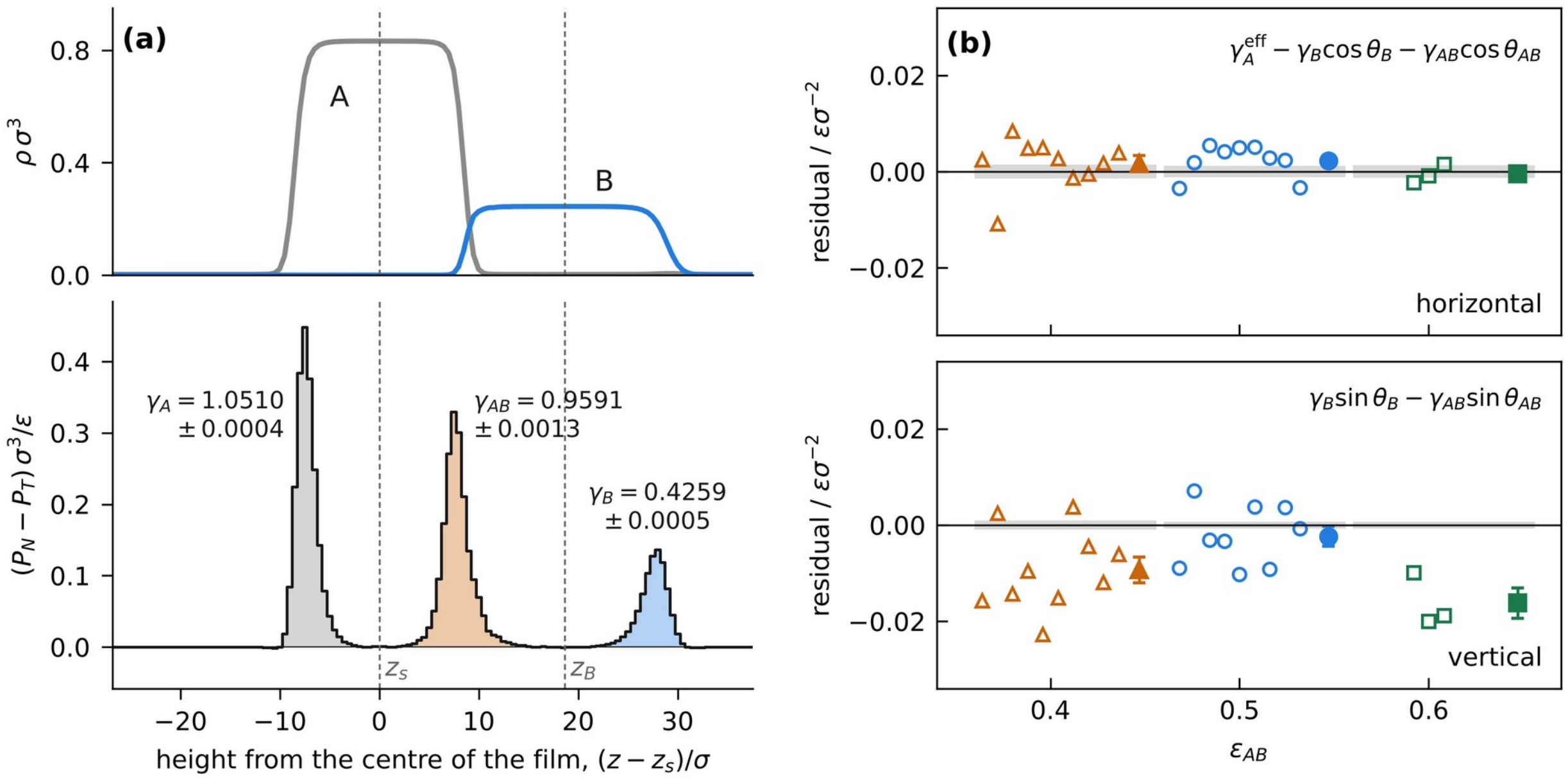

FIG. 2. (a) Planar thick layer of B on the film: density profiles and $P_N - P_T$; the shaded areas are the three tensions (profile of one run, values averaged over five replicas). (b) Residuals of the horizontal and vertical components of the Neumann triangle at the contact line of each band (open symbols) and their mean (filled), with the planar tensions; gray strips, uncertainty from the planar tensions.

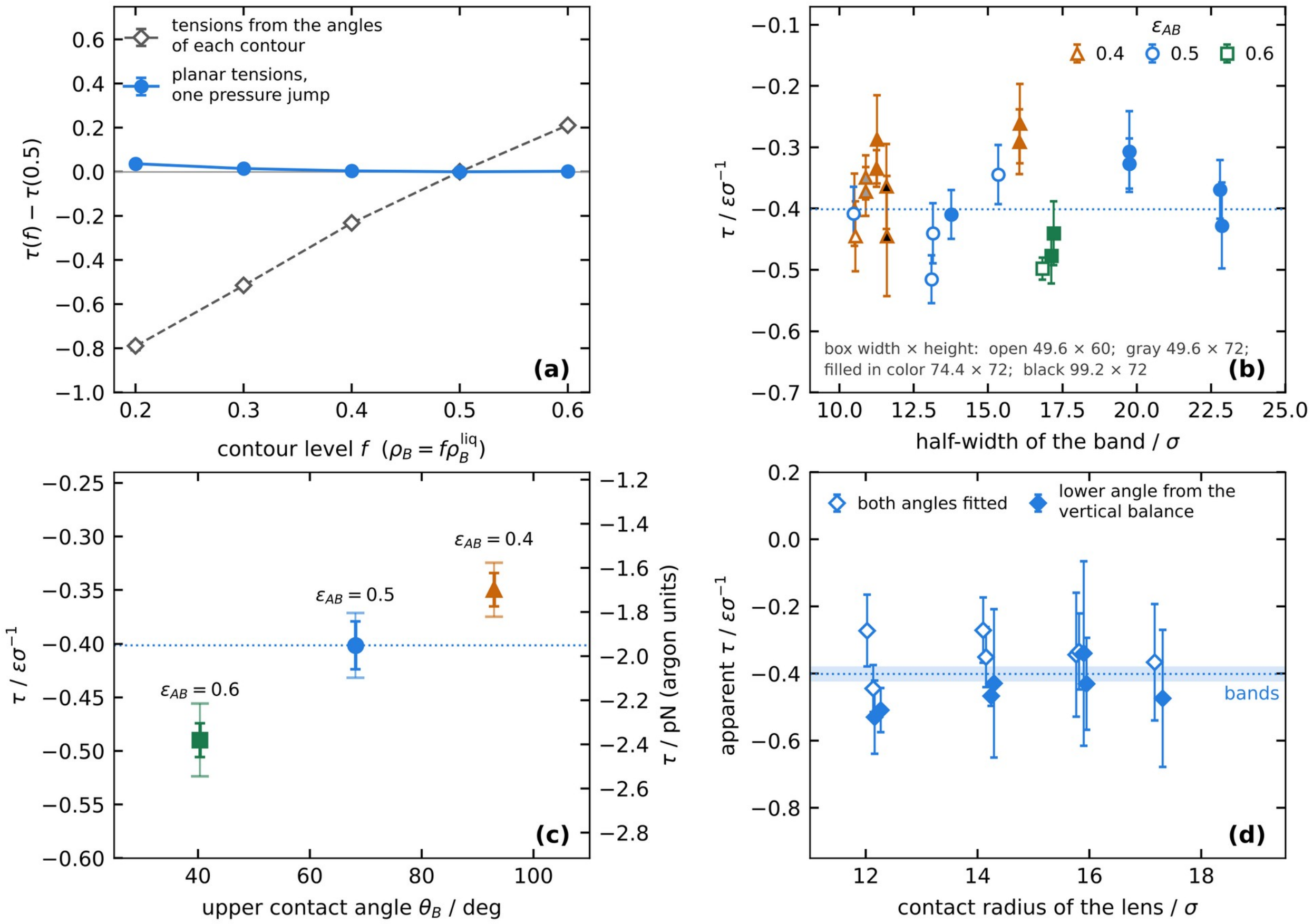

FIG. 3. (a) Change of $\tau$ with the density contour that defines the dividing surfaces, for Eq. (1) and for tensions taken from the angles of each contour. (b) $\tau$ of each band against its half-width, in boxes of width × height 49.6 × 60 (open symbols), 49.6 × 72 (gray), 74.4 × 72 (filled with the color of the pair) and 99.2 × 72 (black); the points are displaced horizontally by up to $0.7\sigma$ to separate bands of equal width; dotted line, weighted mean for $\varepsilon_{AB} = 0.5$. (c) Weighted mean $\tau$ of each pair against the upper contact angle; inner bars statistical, outer bars including the planar tensions. (d) Apparent $\tau$ of circular lenses of $\varepsilon_{AB} = 0.5$ from the horizontal force balance; the shaded strip is the mean of the bands of the same pair with its statistical error.

*(Figure of the End Matter)*

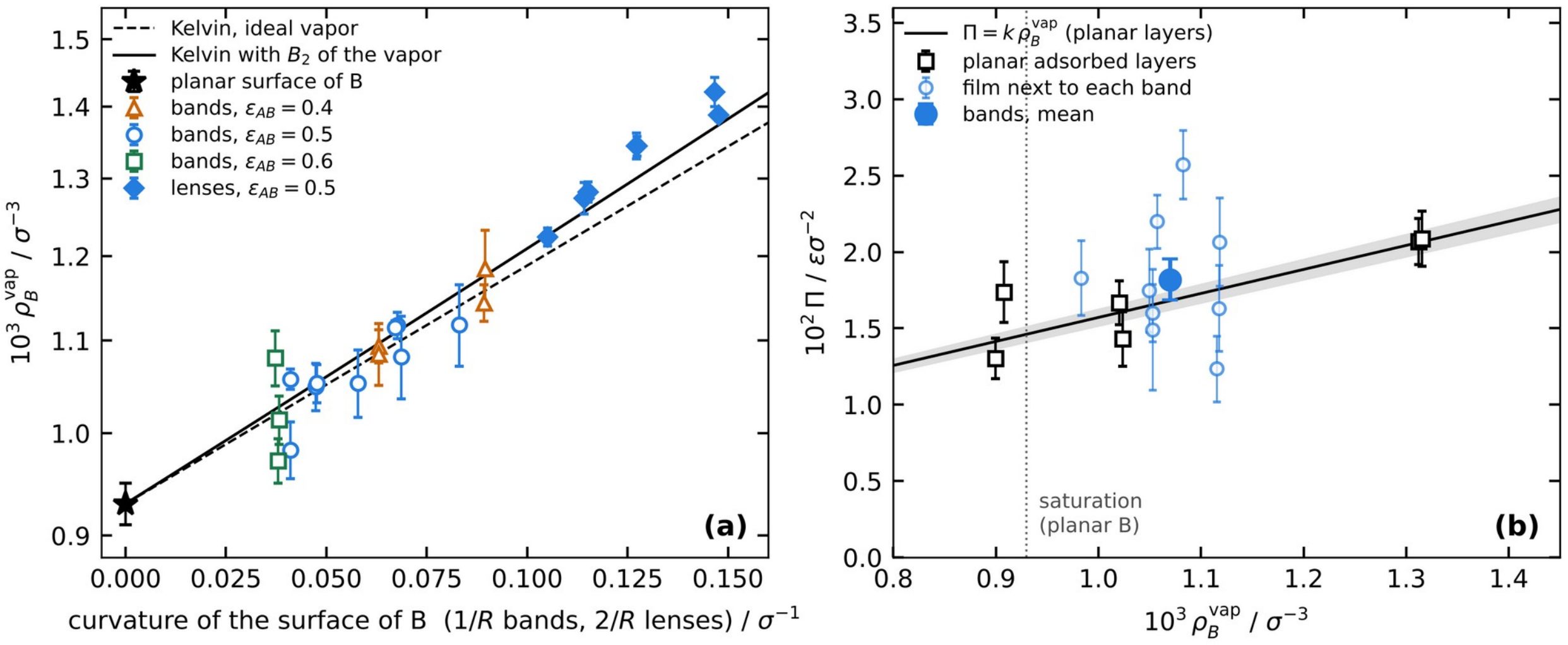

FIG. 4. (a) Density of B in the vapor against the curvature of the surface of B; lines, Kelvin relation with no fitted parameter for an ideal vapor (dashed) and with the second virial coefficient (solid). (b) Surface pressure of the film against the density of B in the vapor for planar adsorbed layers and for the film next to each band.